# Real-Space Visualization of Frustrated Electron Hopping in Tunable Molecular Kagome Lattices

Wooin Yang[1,2], Connor Vernachio[2,3], Chris Howard[2,3], Christopher M. Coger[4], Mykola Telychko[1], Arthur P. Baddorf[1], Marcelo A. Kuroda[4], Panchapakesan Ganesh[1], Wonhee Ko[2,3*], An-Ping Li[1*]

*[1]Center for Nanophase Materials Sciences, Oak Ridge National Laboratory, Oak Ridge, Tennessee 37831, USA*

*[2]Department of Physics and Astronomy, University of Tennessee, Knoxville, Tennessee 37996, USA*

*[3]Center for Advanced Materials and Manufacturing, University of Tennessee, Knoxville, Tennessee 37920, USA.*

*[4]Department of Physics, Auburn University, Auburn, Alabama 36849, USA*

[*] Email: wko@utk.edu, apli@ornl.gov

Frustrated hopping model of kagome lattice predicts formation of flat bands by destructive interference. In crystalline kagome materials, however, interference-driven band flattening coexists with mechanisms involving interlayer hopping and additional non-kagome sublattices, making it challenging to pinpoint the microscopic origin of flat bands. Here, we visualize the formation and evolution of flat bands driven by the frustrated electron hopping in two-dimensional molecular kagome lattices built by atom manipulation with a scanning tunneling microscope. Site-resolved spatial distribution in conductance maps unveil compact localized states formed by destructive interference at the flat-band energies. Tailoring lattice geometry and introducing local defects with atom manipulation show the robustness of flat-band states against variations in hopping strength and resolve their spatial response to local perturbations. Our results reveal real-space manifestation of frustrated hopping and establish a highly tunable experimental platform to simulate quantum phenomena associated with the flat bands.

In flat-band systems, quenched kinetic energy gives rise to a highly degenerate electronic manifold where charge, spin, orbital, and lattice degrees of freedom can become strongly intertwined. Among various proposals to realize flat bands, the frustrated hopping model is distinguished by the formation of perfectly dispersionless band despite finite hopping, enabled by destructive interference among hopping paths [1-3]. The propagation of wavefunction is suppressed, and the resulting eigenstates are spatially confined to a finite set of lattice sites, known as compactly localized states (CLSs). These CLS states provide a real-space framework for designing and engineering flat-band lattices [4-6] and elucidating exotic phenomena arising from frustrated hopping [7-9]**.**

The kagome lattice is a paradigmatic platform for realizing frustration-induced flat bands. In crystalline materials, however, isolating the intrinsic physics of frustrated hopping is complicated by multiorbital electronic structures, interlayer coupling, and additional non-kagome sublattices [10-12]. Although recent investigations of bulk kagome materials have reported flat bands [13-17] and revealed their spatial localization [18-21], definitive experimental identification of CLSs in two-dimensional electronic systems remains elusive. Artificial lattices constructed by atom manipulation have offered an alternative platform in which lattice geometry and electronic hopping can be precisely engineered [4,5,22]. However, how flat-band states respond in real space to controlled modifications of the hopping network remains largely unexplored, particularly in kagome lattices.

Here, we create and tune molecular kagome lattices to investigate the real-space characteristics of frustrated electron hopping using scanning tunneling microscopy/spectroscopy (STM/STS). The normalized differential conductance maps at the flat-band energy reveal site-resolved spectral weight distributions consistent with the local density of states (LDOS) derived from CLS wave functions. By varying lattice distance and introducing site vacancies, we systematically perturb the hopping network and resolve the resulting spatial redistribution of flat-band spectral weight, in agreement with predictions based on CLSs. Our results establish a direct real-space connection between hopping geometry, quantum interference, and electronic localization, revealing the robustness of frustration-induced flat-band states against variations in hopping strength and local lattice perturbations.

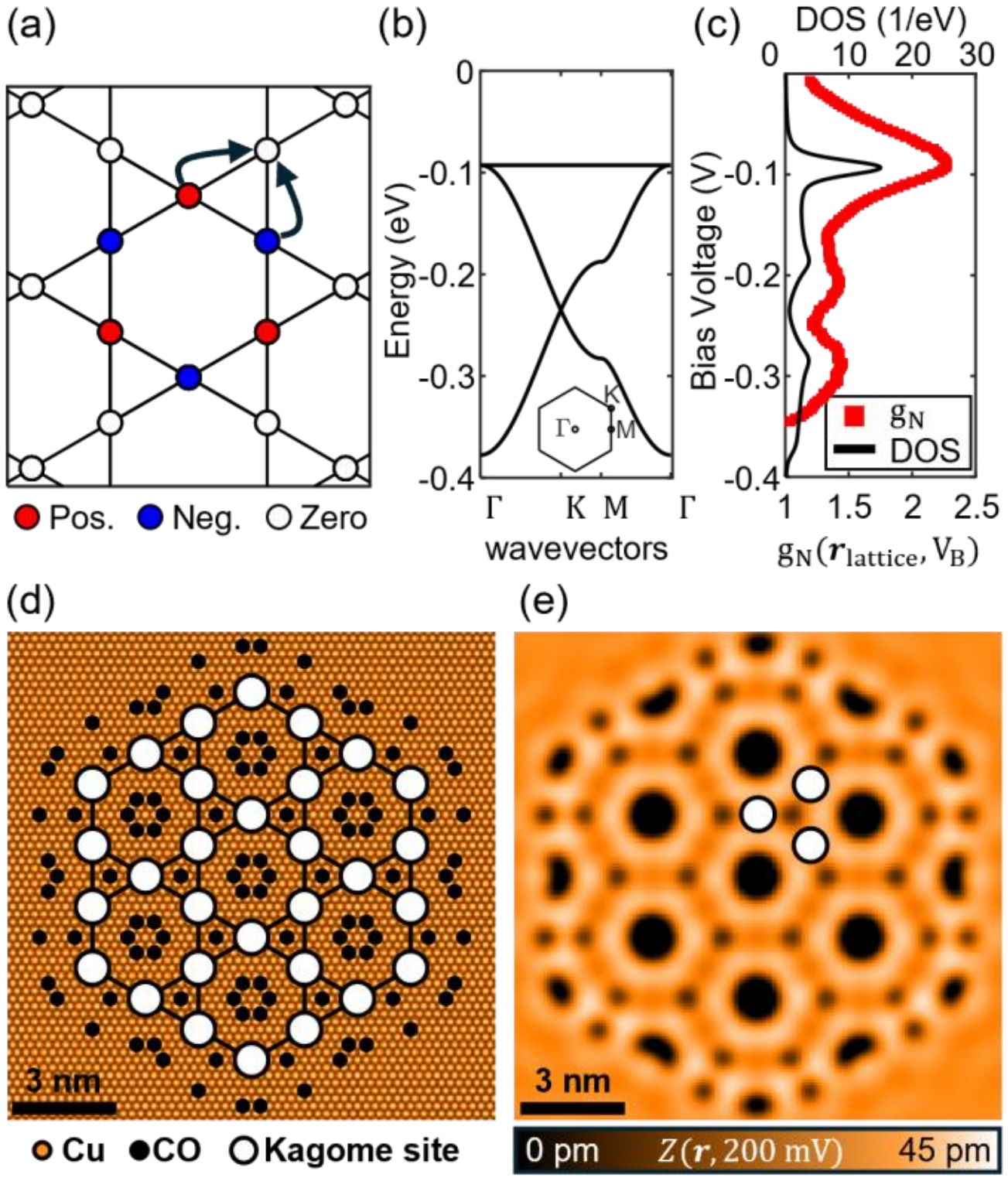

Fig. 1. (a) A schematic diagram of a CLS in the kagome lattice. Red, blue, and white represent sites with amplitude of wavefunction being positive, negative, and zero, respectively. (b) Band structure of the kagome lattice calculated from a tight-binding model considering only nearest-neighbor hopping. (c) Density of states calculated from the tight-binding model (black curve), and normalized differential conductance measured on the molecular kagome lattice (red markers). (d) Configuration of CO molecules (black dots) to realize the molecular kagome lattice (white circles) on Cu(111) surface lattices (orange dots). (e) Measured STM image of the molecular kagome lattice (bias voltage $V_B$ = 200 mV, tunneling current $I_t$ = 20 pA). Black dots are CO molecules, and white circles are kagome lattice sites.

Figure 1(a) illustrates a CLS formation in the kagome lattice with uniform nearest-neighbor (NN) hopping. The wavefunction is a coherent quantum superposition localized within six sites of a hexagon with equal amplitude and alternating phases. NN hopping is frustrated at the surrounding zero-amplitude sites due to the destructive interference, constituting a CLS as a spatially localized eigenstate. Due to its localized nature, the CLS forms a completely flat band [Fig. 1(b)] that results in diverging density of states at the flat-band energy [Fig. 1(c), black line]. In real materials, however, kagome flat bands gain finite dispersion due to deviation from the ideal NN model.

Artificial lattices constructed by atom manipulation offer a controllable approach to realize CLS and flat bands in kagome lattices. Here, we impose a periodic potential on nearly free electron states by arranging individual molecules in atomic precision [23]. Specifically, we use Cu(111) surface states as quasi two-dimensional electron states and manipulate individual carbon monoxide (CO) molecules that act as repulsive scatterers [24]. Manipulating individual molecules with STM allows us to build atomically precise artificial lattices with desired hopping geometries [5,22,24-28]. The molecular kagome lattice is realized by arranging CO molecules to create the anti-lattice of the kagome lattice [Fig. 1(d) and (e)]. Each kagome lattice site is defined by its six surrounding CO molecules. To obtain a well-defined lattice boundary, additional CO molecules are placed at the positions of weakly defined lattice sites where confinement arises from only three surrounding molecules. A total of 108 molecules form the two-dimensional lattice structure visualized using an orange color scale in Fig. 1(e), preserving the six-fold rotational symmetry of the kagome lattice in the finite-size structure. Its electronic structure is investigated by measuring differential conductance spectra, $\mathrm{d}I/\mathrm{d}V(V_B)$. To account for the extrinsic contribution from the substrate and the STM tip, the spectra are normalized by a reference spectrum measured on bare Cu surface as

$$\mathrm{g}_N(\boldsymbol{r}, V_B) = \frac{dI/dV(\boldsymbol{r}, V_B)}{dI/dV(\boldsymbol{r}_{\mathrm{Cu}}, V_B)}, \tag{1}$$

The spectrum measured at the innermost site shows the closest agreement with DOS calculated from the NN tight-binding model [Fig. 1(c)]. The characteristic features of the kagome lattice, such as a peak associated with the flat-band, a dip at the Dirac-point, and bumps arising from van Hove singularities at saddle points, are consistently observed at all lattice sites [Fig. S1].

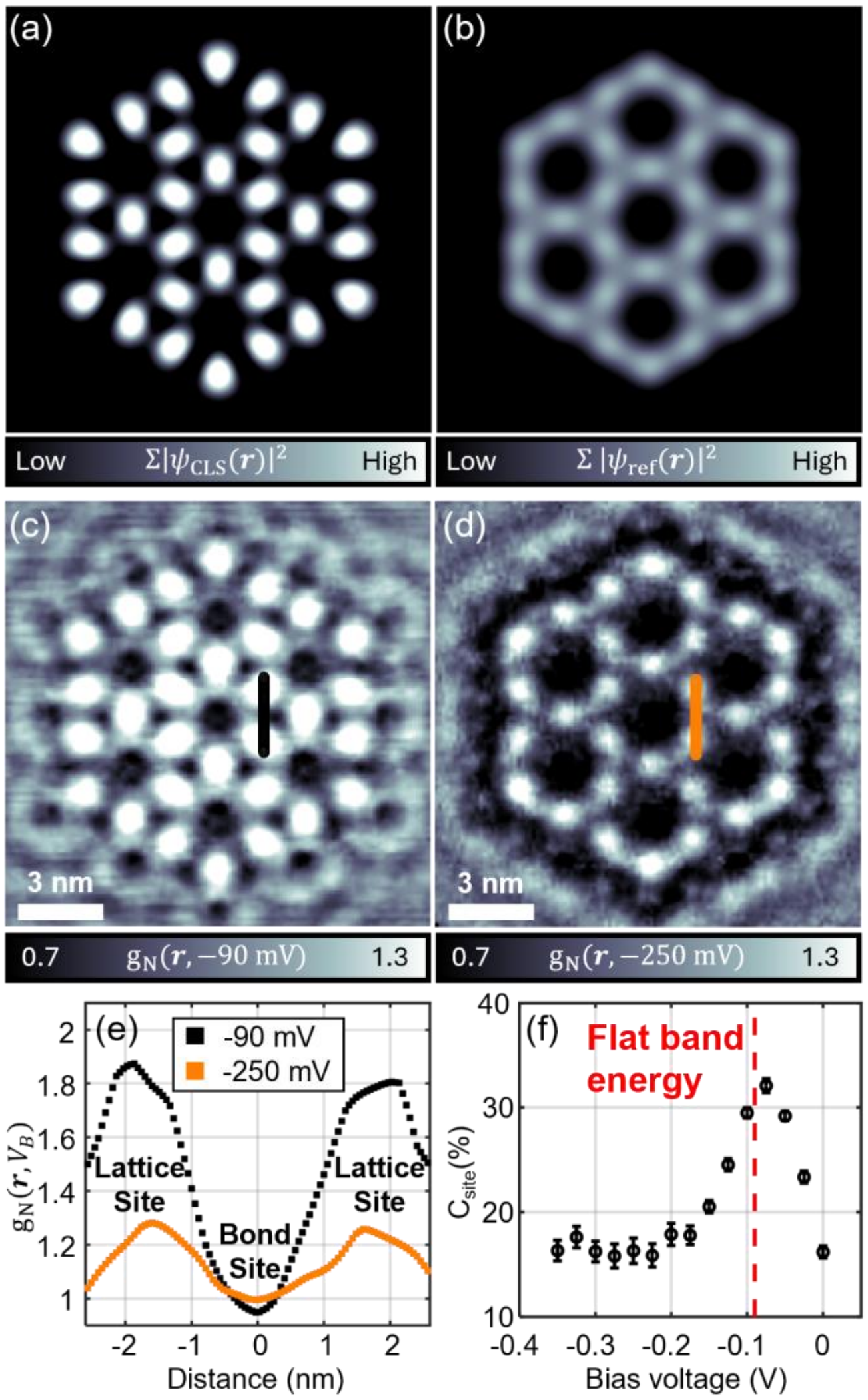

Fig. 2. LDOS calculated with (a) the alternating phase and (b) the uniform phase. Normalized conductance maps of the molecular kagome lattice measured at (c) $V_B$ = -90 mV and (d) $V_B$ = -250 mV. (e) Line profiles of $\mathrm{g_N}(\boldsymbol{r}, V_B)$ at $V_B$ = -90 mV (black) and $V_B$ = -250 mV (orange), extracted along the lines of corresponding colors at (c) and (d), respectively. (f) Averaged $\mathrm{C_{site}}$ as a function of bias voltage. Error bars represent the standard error over the innermost lattice sites.

The site-resolved normalized conductance map of molecular kagome lattice was further compared with the theoretical LDOS calculated from the real-space character of CLS. We construct a CLS wavefunction localized on a hexagon by assigning Gaussian envelopes to each lattice site as

$$\psi_j^{\mathrm{hex}}(\boldsymbol{r}) = \sum_{k=1}^{6} (-1)^k \exp\left(-\frac{\left|\boldsymbol{r}-\boldsymbol{r}_{j,k}\right|^2}{2\sigma^2}\right), \tag{2}$$

where the index $j$ labels the seven hexagons constituting the kagome lattice; the index $k$ labels successive sites along the $j$-th hexagon; $\boldsymbol{r}_{j,k}$ is the real-space position of the $k$-th lattice site in the $j$-th hexagon; and $\sigma$ is the standard deviation of the Gaussian functions. Following Ref. [3], we obtain CLS wavefunctions from linear combinations of $\psi_j^{\mathrm{hex}}(\boldsymbol{r})$ as

$$\psi_{\mathrm{CLS}}(\boldsymbol{r}) = \mathcal{N} \sum_{j=1}^{7} c_j \psi_j^{\mathrm{hex}}(\boldsymbol{r}), \tag{3}$$

where $c_j = 0, 1$; and $\mathcal{N}$ is a normalization constant. Figure S2 shows representative CLS wavefunctions, in which the alternating phase structure suppresses the wavefunction amplitude at the midpoints between neighboring lattice sites (mid-bond sites). The LDOS of the whole lattice is evaluated by summing the squared amplitudes of all CLS wavefunctions as $\Sigma|\psi_{\mathrm{CLS}}(\boldsymbol{r})|^2$ [29]. Figure 2(a) shows the resulting LDOS map using a greyscale colormap. The high intensity is concentrated around the lattice sites, while the mid-bond sites exhibit negligible intensity. At each lattice site, the distribution of LDOS is elongated toward the adjacent hexagonal plaquettes. This elongation is less pronounced at boundary sites, which are involved in a restricted set of CLSs. In contrast, when we construct a reference wave function $\psi_{\mathrm{ref}}(\boldsymbol{r})$ with uniform phase, the intensity contrast between the lattice sites and bonding sites is substantially reduced, and the LDOS spreads from each lattice site without a preferred direction [Fig. 2(b)].

We compare these theoretical calculations with the measured conductance maps $\mathrm{g_N}(\boldsymbol{r}, V_B)$ at $V_B$ = -90 mV [Fig. 2(c)] and -250 mV [Fig. 2(d)], which are the energies of the flat band and the dispersive bands, respectively. $\mathrm{g_N}(\boldsymbol{r}, -90\ \mathrm{mV})$ exhibits a sharper contrast between lattice and bonding sites than $\mathrm{g_N}(\boldsymbol{r}, -250\ \mathrm{mV})$. Moreover, the elongated bright spots at the lattice sites emerge only in the $\mathrm{g_N}(\boldsymbol{r}, V_B)$ map at -90 mV, as predicted from the $\sum|\psi_{\mathrm{CLS}}(\boldsymbol{r})|^2$. Comparing line profiles extracted from the same position in both $\mathrm{g_N}(\boldsymbol{r}, V_B)$ maps provide a clear distinction between two energies [Fig. 2(e)]. $\mathrm{g_N}(\boldsymbol{r}, -90\ \mathrm{mV})$ exhibits higher intensity at the lattice sites and lower intensity at the bonding sites when compared with $\mathrm{g_N}(\boldsymbol{r}, -250\ \mathrm{mV})$, consistent with the theoretical calculation. To quantify this lattice-to-bonding site contrast, we define a $\mathrm{C_{site}}(V_B)$ as

$$\mathrm{C_{site}}(V_B) = \frac{\mathrm{g_N}(\boldsymbol{r}_{\mathrm{lattice}}, V_B) - \mathrm{g_N}(\boldsymbol{r}_{\mathrm{bond}}, V_B)}{\mathrm{g_N}(\boldsymbol{r}_{\mathrm{lattice}}, V_B) + \mathrm{g_N}(\boldsymbol{r}_{\mathrm{bond}}, V_B)}, \tag{3}$$

where $\boldsymbol{r}_{\mathrm{lattice}}$ and $\boldsymbol{r}_{\mathrm{bond}}$ denote the position of a lattice site and neighboring bonding sites, respectively. Figure 2(f) shows the $\mathrm{C_{site}}(V_B)$, averaged over the six innermost lattice sites and the corresponding bonding sites. The $\mathrm{C_{site}}(V_B)$ increases as the bias voltage approaches the flat-band energy. We note that surface atom-resolved tight-binding model, based on parameterizations derived from first principles, also reproduce these spatial features, indicating that the CLS characteristic is preserved even if we include the realistic electronic structure of Cu(111) to the calculations [Fig. S3].

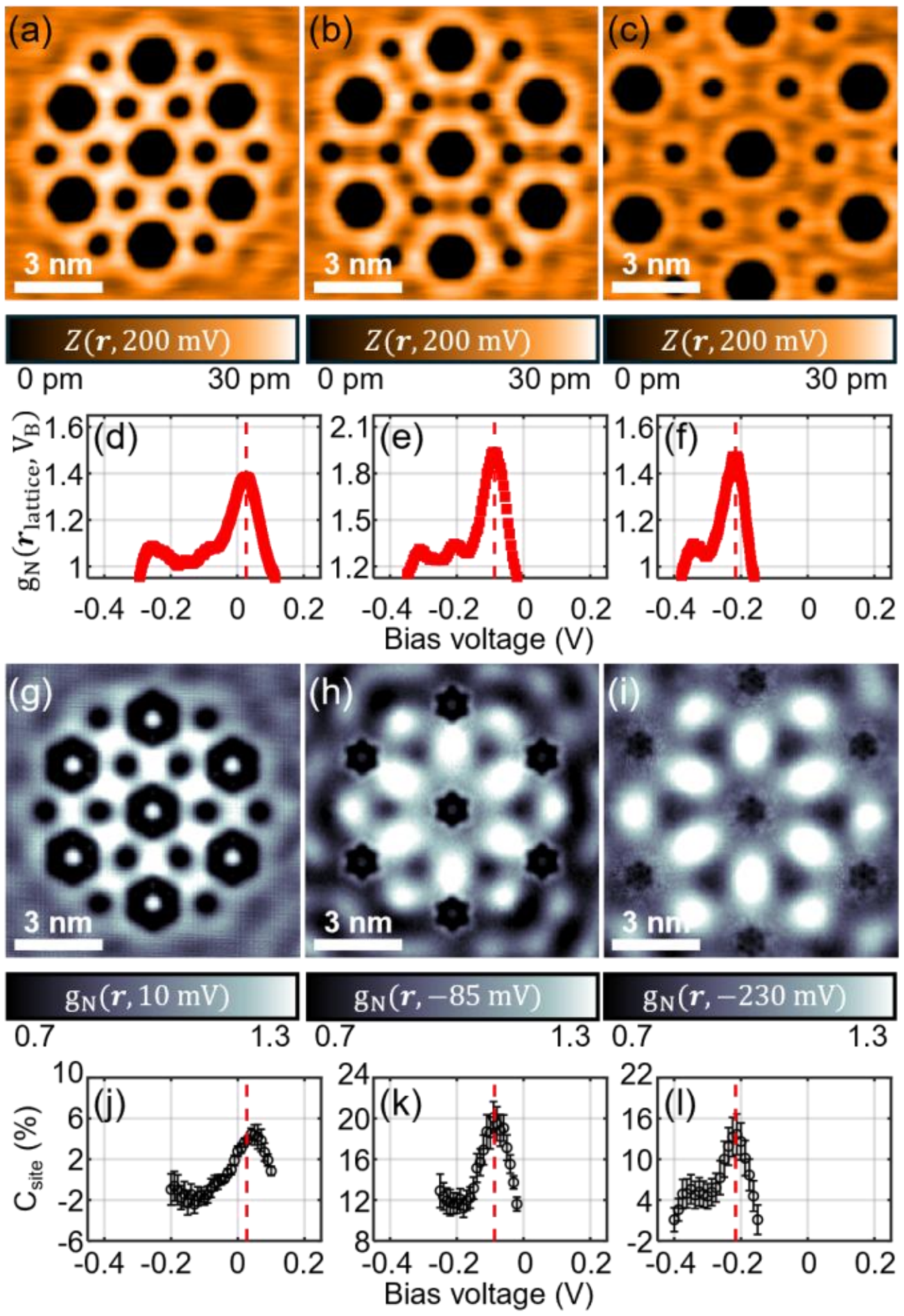

Fig. 3. Molecular kagome lattices with three different lattice constants: (a,d,g,j) 3.1 nm, (b,e,h,k) 3.5 nm, (c,f,i,l) 4.4 nm. (a-c) STM images measured at $V_B$ = -200 mV. (d-f) $g_N(\boldsymbol{r}_{\mathrm{site}}, V_B)$ measured at the innermost sites. (g-i) $g_N(\boldsymbol{r}, V_B)$ maps measured at the corresponding flat band energies of 10 mV, -85 mV, and -230 mV, respectively. (j-l) $C_{\mathrm{site}}$ extracted from $g_N(\boldsymbol{r}, V_B)$ maps. Red dashed lines in (d-f) and (j-l) indicate the flat band energies.

The hopping amplitude is tuned by varying the lattice constant of molecular kagome lattices, while examining the CLSs and flat band from frustrated hopping. We constructed molecular kagome lattices with different lattice constants of 3.1, 3.5, and 4.4 nm [Fig. 3(a–c)]. Although the lattice is constructed with smaller number of CO molecules here, the key electronic features are same as the larger one in Fig. 1(e) as compared in Fig. S4. Figure 3(d-f) shows the normalized conductance spectra acquired on the lattices shown in Fig. 3(a-c), respectively. The spectra show the shift in the flat-band energy for different lattice constants, while the key spectral features of the frustrated hopping model are consistently observed in all lattices. Fitting the spectra with the tight-binding model produces the NN hopping amplitude of 64, 48, and 29 meV, and next-nearest-neighbor (NNN) hopping amplitude of 0, 0, and 2 meV for lattice constants of 3.1, 3.5, and 4.4 nm, respectively. The corresponding FWHMs of the flat-band peaks are 100, 93, and 71 mV for these lattice constants. The flat-band bandwidths increase much more slowly than the hopping constant, in contrast to the dispersive-band bandwidths that are expected to scale linearly with the hopping constant.

For each lattice constant, normalized conductance maps were measured over energy ranges of the flat band and dispersive bands. Across all three lattice constants, the characteristic CLS features emerge at the flat-band energy that is absent at dispersive-band energies [Fig. S5]. Figures 3(g-i) show that the normalized conductance is high at the lattice sites while suppressed at the bonding sites at the energies of flat band. Consistently, the $C_{\text{site}}$ reaches its maximum at the flat-band energies [Fig. 3(j–l)]. These results show that the CLS-based real-space features remain evident at the flat-band energy upon changes in the lattice constant, reflecting the robustness of the flat-band states against the change of hopping constant.

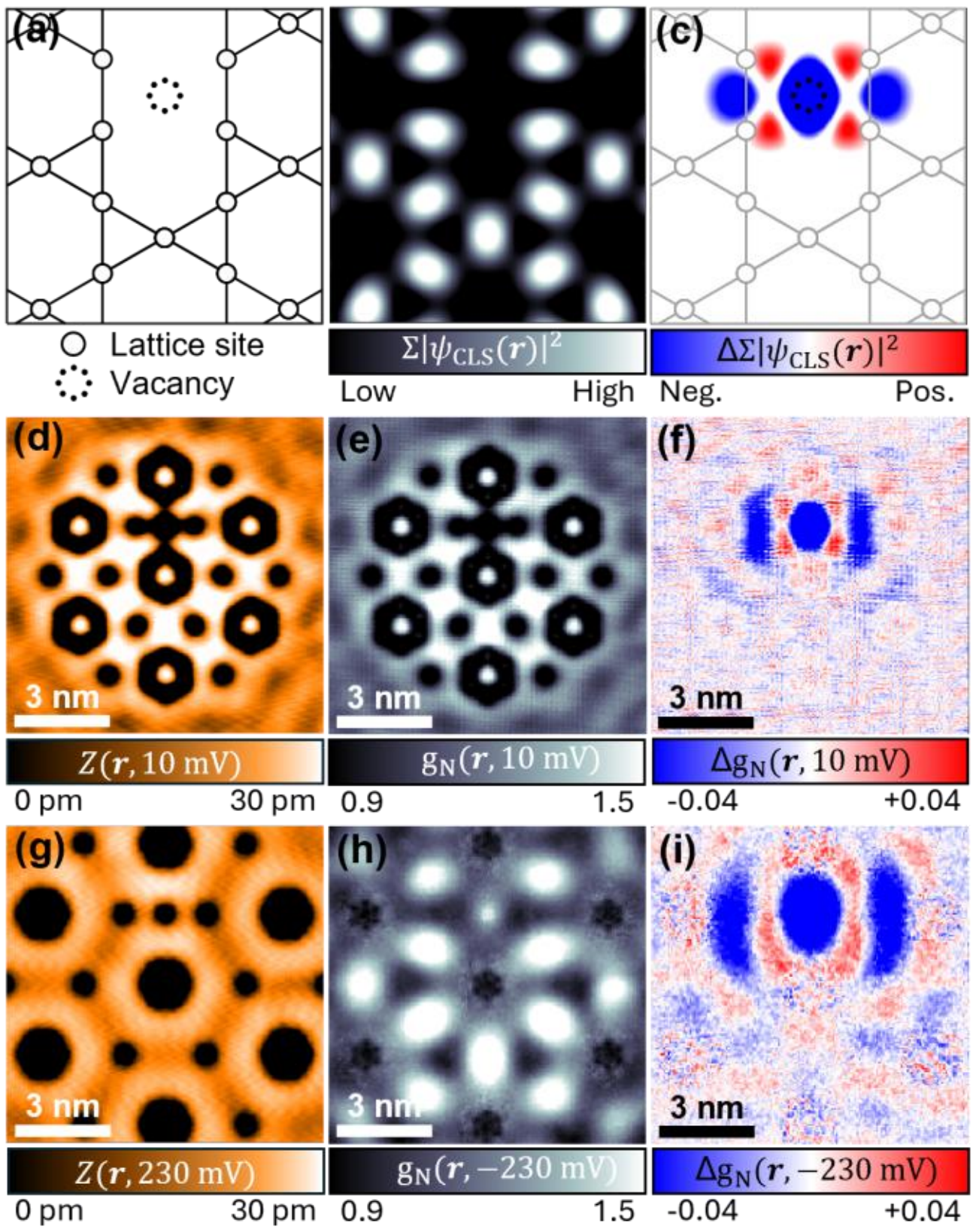

Fig. 4. (a) Schematic diagram of the defective kagome lattice including a vacancy. (b) Theoretically calculated LDOS of the defective kagome lattice. (c) Difference of calculated LDOS after subtracting Fig. 2(a) from Fig. 4(b) around the defective site. The schematic shown in (a) is overlaid as a guide to the eyes. Constructed molecular kagome lattices with a vacancy-like defect, with different lattice constants of (d,e,f) 3.1 nm and (g,h,i) 4.4 nm. (d,g) STM images and (e,h) $g_N(\boldsymbol{r}, V_B)$ maps measured at the corresponding flat band energies. (f,i) Difference maps of $g_N(\boldsymbol{r}, V_B)$ obtained by subtracting Fig. 3(g) and Fig. 3(i) from (e) and (h), respectively.

Furthermore, we introduced an atomic defect to visualize response of the flat-band states to the lattice perturbation. Figure 4(a) illustrates the location of single vacancy introduced to the kagome lattice. Such a defect lifts the local degeneracy of CLSs, reducing the number of coherently superposed states at its nearest-neighbor sites. The defective lattice no longer supports the CLSs, which have nonzero amplitude at the vacancy [Fig. S6]. Only CLSs with zero amplitude at the vacancy site remain intact [Fig. S7]. Figure 4(b) shows the LDOS calculated from these remaining CLSs, with a clear suppression at the vacancy. The effect of vacancy is highlighted in the difference between the LDOS maps of the pristine lattice [Fig. 2(a)] and the defective lattice [Fig. 4(a)], which reveals wavefunction modulation around the vacancy [Fig. 4(c)]. The LDOS increases at the bonding sites between the vacancy and its NNs, while the LDOS decreases at the bonding sites between the neighboring NNs. Notably, the modulation induced by the vacancy is confined to the nearest bonding and lattice sites, confirming the highly localized nature of CLS.

To experimentally verify these vacancy-induced modulations, we placed additional CO molecules in molecular kagome lattices. Figures 4(d) and 4(g) show two defective structures with lattice constants of 3.1 nm and 4.4 nm, respectively. In both structures, the vacancy was introduced at an innermost lattice site. CO molecules were positioned to produce a symmetric repulsive potential centered at the kagome lattice site as described in Fig. S8. Figures 4(e) and 4(h) present the corresponding $\mathrm{g_N}(\boldsymbol{r}, V_B)$ maps measured at the respective flat-band energies. In both cases, the normalized conductance is locally suppressed at the lattice sites where additional CO molecules were placed, confirming that these sites effectively create vacancies in the kagome structure. $\mathrm{d}I/\mathrm{d}V$ spectra also show that the flat-band peak is suppressed at the vacancy [Fig. S9]. The difference maps are obtained by subtracting the pristine $\mathrm{g_N}(\boldsymbol{r}, V_B)$ in Fig. 3(g) and 3(i) from the corresponding $\mathrm{g_N}(\boldsymbol{r}, V_B)$ with a vacancy. Both difference maps exhibit the spatial modulation consistent with the CLS-based prediction [Fig. 4(f) and 4(i)], demonstrating the compactly localized nature of electronic states in molecular kagome lattices. We note that there exists small but finite trace of defect wavefunction beyond the NN lattice sites, which becomes more distinct for larger lattice constant [Fig. 4(i)]. Such trace comes from the finite NNN hopping, providing a clear visualization of vacancy-induced perturbations in the formation of flat bands in molecular kagome lattices.

In conclusion, we visualize the real-space creation of CLSs to simulate flat bands in frustrated 2D molecular kagome lattices. Destructive interference imposes directional constraints on the spreading of the flat-band states, giving rise to a pronounced lattice-to-bonding site contrast and an elongated wavefunction distribution. Introduction of a defect site locally disrupts the formation of nearby CLSs, leading to characteristic spatial modulation of the flat-band states. Robustness of flat bands against the variations of hopping constant validates the kagome lattice as an ideal platform to simulate frustrated hopping behaviors, opening door to further tailoring flat-band wavefunctions to realize many-body quantum phenomena [30-36].

*Acknowledgements*- We thank Chang-geun Oh for valuable discussions. The work was supported by the Center for Nanophase Materials Sciences (CNMS), which is a U.S. Department of Energy, Office of Science User Facility at Oak Ridge National Laboratory. C.M.C. acknowledges partial support from the National Science Foundation under Grant No. 1848344.

[1] B. Sutherland, Localization of electronic wave functions due to local topology, Phys. Rev. B **34**, 5208 (1986).

[2] M. Kohmoto and B. Sutherland, Electronic states on a Penrose lattice, Phys. Rev. Lett. **56**, 2740 (1986).

[3] D. L. Bergman, C. J. Wu, and L. Balents, Band touching from real-space topology in frustrated hopping models, Phys. Rev. B **78**, 125104 (2008).

[4] H. T. Li, W. L. Fan, Z. X. Zhang, R. G. Yan, T. Z. Ji, S. Y. Wang, L. Sun, G. Chen, B. F. Miao, and H. F. Ding, Cluster-Decorated Lieb Lattice: A Convenient and Reliable Platform for Tuning Flat-Band Energy, Phys. Rev. Lett. **137**, 176401 (2026).

[5] M. R. Slot, T. S. Gardenier, P. H. Jacobse, G. C. P. van Miert, S. N. Kempkes, S. J. M. Zevenhuizen, C. M. Smith, D. Vanmaekelbergh, and I. Swart, Experimental realization and characterization of an electronic Lieb lattice, Nat. Phys. **13**, 672 (2017).

[6] W. Maimaiti, A. Andreanov, and S. Flach, Flat-band generator in two dimensions, Phys. Rev. B **103**, 165116 (2021).

[7] J. D. Bodyfelt, D. Leykam, C. Danieli, X. Yu, and S. Flach, Flatbands under correlated perturbations, Phys. Rev. Lett. **113**, 236403 (2014).

[8] S. Lee, S. H. Lee, and B. J. Yang, Embedding Independent Length Scale of Flat Bands, Phys. Rev. Lett. **137**, 016401 (2026).

[9] M. Thinel, X. Huang, D. G. Chica, S. Turkel, S. E. Rossi, C. S. Koay, H. Li, W. Mihalyi-Koch, B. Samanta, M. Holbrook, A. Devarakonda, L. M. Nashabeh, A. B. Georgescu, X. Roy, X. Zhu, A. N. Pasupathy, and R. Queiroz, Electronic bound states in the continuum in a two-dimensional metal, Science **394**, 429 (2026).

[10] Z. Liu, M. Li, Q. Wang, G. Wang, C. Wen, K. Jiang, X. Lu, S. Yan, Y. Huang, D. Shen, J. X. Yin, Z. Wang, Z. Yin, H. Lei, and S. Wang, Orbital-selective Dirac fermions and extremely flat bands in frustrated kagome-lattice metal CoSn, Nat. Commun. **11**, 4002 (2020).

[11] S. Samanta, H. Park, C. Lee, S. Jeon, H. Cui, Y. X. Yao, J. Hwang, K. Y. Choi, and H. S. Kim, Emergence of flat bands and ferromagnetic fluctuations via orbital-selective electron correlations in Mn-based kagome metal, Nat. Commun. **15**, 5376 (2024).

[12] X. H. Chen and Y. L. Wang, Reinforcement of flat bands in a bilayer kagome metal, Phys. Rev. B **111**, 205120 (2025).

[13] Z. Lin, J. H. Choi, Q. Zhang, W. Qin, S. Yi, P. Wang, L. Li, Y. Wang, H. Zhang, Z. Sun, L. Wei, S. Zhang, T. Guo, Q. Lu, J. H. Cho, C. Zeng, and Z. Zhang, Flatbands and Emergent Ferromagnetic Ordering in Fe_3Sn_2 Kagome Lattices, Phys. Rev. Lett. **121**, 096401 (2018).

[14] J. X. Yin, S. S. Zhang, G. Q. Chang, Q. Wang, S. S. Tsirkin, Z. Guguchia, B. Lian, H. B. Zhou, K. Jiang, I. Belopolski, N. Shumiya, D. Multer, M. Litskevich, T. A. Cochran, H. Lin, Z. Q. Wang, T. Neupert, S. Jia, H. C. Lei, and M. Z. Hasan, Negative flat band magnetism in a spin-orbit-coupled correlated kagome magnet, Nat. Phys. **15**, 443 (2019).

[15] M. Kang, L. Ye, S. Fang, J. S. You, A. Levitan, M. Han, J. I. Facio, C. Jozwiak, A. Bostwick, E. Rotenberg, M. K. Chan, R. D. McDonald, D. Graf, K. Kaznatcheev, E. Vescovo, D. C. Bell, E. Kaxiras, J. van den Brink, M. Richter, M. Prasad Ghimire, J. G. Checkelsky, and R. Comin, Dirac fermions and flat bands in the ideal kagome metal FeSn, Nat. Mater. **19**, 163 (2020).

[16] S. Peng, Y. Han, G. Pokharel, J. Shen, Z. Li, M. Hashimoto, D. Lu, B. R. Ortiz, Y. Luo, H. Li, M. Guo, B. Wang, S. Cui, Z. Sun, Z. Qiao, S. D. Wilson, and J. He, Realizing Kagome Band Structure in Two-Dimensional Kagome Surface States of RV_6Sn_6 (R=Gd, Ho), Phys. Rev. Lett. **127**, 266401 (2021).

[17] H. Lee, C. Lyi, T. Lee, H. Na, J. Kim, S. Lee, Y. Kim, A. Rajapitamahuni, A. K. Kundu, E. Vescovo, B. G. Park, C. Kim, C. H. Ahn, F. J. Walker, J. S. Oh, B. G. Jang, Y. Kim, B. Sohn, and T. Park, Coexisting kagome and heavy fermion flat bands in YbCr6Ge6, Nat. Commun. **17**, 4165 (2026).

[18] Z. Li, J. Zhuang, L. Wang, H. Feng, Q. Gao, X. Xu, W. Hao, X. Wang, C. Zhang, K. Wu, S. X. Dou, L. Chen, Z. Hu, and Y. Du, Realization of flat band with possible nontrivial topology in electronic Kagome lattice, Sci. Adv. **4**, eaau4511 (2018).

[19] C. Y. Chen, J. C. Zheng, R. P. Yu, S. Sankar, K. T. Law, H. C. Po, and B. Jaeck, Visualizing the localized electrons of a kagome flat band, Phys. Rev. Res. **5**, 043269 (2023).

[20] D. Multer, J. X. Yin, M. S. Hossain, X. Yang, B. C. Sales, H. Miao, W. R. Meier, Y. X. Jiang, Y. F. Xie, P. C. Dai, J. P. Liu, H. B. Deng, H. C. Lei, B. Lian, and M. Z. Hasan, Imaging real-space flat band localization in kagome magnet FeSn, Commun. Mater. **4**, 17 (2023).

[21] R. Yin, X. Zhu, Q. Fu, T. Hu, L. Wan, Y. Wu, Y. Liang, Z. Wang, Z. L. Qiu, Y. Z. Tan, C. Ma, S. Tan, W. Hu, B. Li, Z. F. Wang, J. Yang, and B. Wang, Artificial kagome lattices of Shockley surface states patterned by halogen hydrogen-bonded organic frameworks, Nat. Commun. **15**, 2969 (2024).

[22] S. N. Kempkes, M. R. Slot, S. E. Freeney, S. J. M. Zevenhuizen, D. Vanmaekelbergh, I. Swart, and C. M. Smith, Design and characterization of electrons in a fractal geometry, Nat. Phys. **15**, 127 (2019).

[23] C. H. Park and S. G. Louie, Making massless Dirac fermions from a patterned two-dimensional electron gas, Nano Lett **9**, 1793 (2009).

[24] K. K. Gomes, W. Mar, W. Ko, F. Guinea, and H. C. Manoharan, Designer Dirac fermions and topological phases in molecular graphene, Nature **483**, 306 (2012).

[25] S. N. Kempkes, M. R. Slot, J. J. van den Broeke, P. Capiod, W. A. Benalcazar, D. Vanmaekelbergh, D. Bercioux, I. Swart, and C. Morais Smith, Robust zero-energy modes in an electronic higher-order topological insulator, Nat. Mater. **18**, 1292 (2019).

[26] S. E. Freeney, J. J. van den Broeke, A. J. J. Harsveld van der Veen, I. Swart, and C. Morais Smith, Edge-Dependent Topology in Kekule Lattices, Phys. Rev. Lett. **124**, 236404 (2020).

[27] D. J. Trainer, S. Srinivasan, B. L. Fisher, Y. Zhang, C. R. Pfeiffer, S. W. Hla, P. Darancet, and N. P. Guisinger, Artificial Graphene Nanoribbons: A Test Bed for Topology and Low-Dimensional Dirac Physics, Acs Nano **16**, 16085 (2022).

[28] G. Narasimha, M. Telychko, W. Yang, A. P. Baddorf, P. Ganesh, A. P. Li, and R. Vasudevan, Automated Construction of Artificial Lattice Structures with Designer Electronic States, Acs Nano **20**, 3393 (2026).

[29] J. Tersoff and D. R. Hamann, Theory of the scanning tunneling microscope, Phys. Rev. B **31**, 805 (1985).

[30] A. Mielke, Ferromagnetism in the Hubbard-Model on Line Graphs and Further Considerations, J. Phys. A: Math. Gen. **24**, 3311 (1991).

[31] H. Tasaki, Ferromagnetism in the Hubbard models with degenerate single-electron ground states, Phys. Rev. Lett. **69**, 1608 (1992).

[32] S. Peotta and P. Torma, Superfluidity in topologically nontrivial flat bands, Nat. Commun. **6**, 8944 (2015).

[33] A. Julku, S. Peotta, T. I. Vanhala, D. H. Kim, and P. Torma, Geometric Origin of Superfluidity in the Lieb-Lattice Flat Band, Phys. Rev. Lett. **117**, 045303 (2016).

[34] J. Herzog-Arbeitman, V. Peri, F. Schindler, S. D. Huber, and B. A. Bernevig, Superfluid Weight Bounds from Symmetry and Quantum Geometry in Flat Bands, Phys. Rev. Lett. **128**, 087002 (2022).

[35] S. A. Chen and K. T. Law, Ginzburg-Landau Theory of Flat-Band Superconductors with Quantum Metric, Phys. Rev. Lett. **132**, 026002 (2024).

[36] Z. C. F. Li, Y. X. Deng, S. A. Chen, D. K. Efetov, and K. T. Law, Flat band Josephson junctions with quantum metric, Phys. Rev. Res. **7**, 023273 (2025).

[37] P. Giannozzi, O. Andreussi, T. Brumme, O. Bunau, M. Buongiorno Nardelli, M. Calandra, R. Car, C. Cavazzoni, D. Ceresoli, M. Cococcioni, N. Colonna, I. Carnimeo, A. Dal Corso, S. de Gironcoli, P. Delugas, R. A. DiStasio, Jr., A. Ferretti, A. Floris, G. Fratesi, G. Fugallo, R. Gebauer, U. Gerstmann, F. Giustino, T. Gorni, J. Jia, M. Kawamura, H. Y. Ko, A. Kokalj, E. Kucukbenli, M. Lazzeri, M. Marsili, N. Marzari, F. Mauri, N. L. Nguyen, H. V. Nguyen, A. Otero-de-la-Roza, L. Paulatto, S. Ponce, D. Rocca, R. Sabatini, B. Santra, M. Schlipf, A. P. Seitsonen, A. Smogunov, I. Timrov, T. Thonhauser, P. Umari, N. Vast, X. Wu, and S. Baroni, Advanced capabilities for materials modelling with Quantum ESPRESSO, J Phys Condens Matter **29**, 465901 (2017).

[38] J. P. Perdew, K. Burke, and M. Ernzerhof, Generalized gradient approximation made simple (vol 77, pg 3865, 1996), Phys. Rev. Lett. **78**, 1396 (1997).

[39] M. Dion, H. Rydberg, E. Schröder, D. C. Langreth, and B. I. Lundqvist, Van der waals density functional for general geometries Phys. Rev. Lett. **92**, 246401 (2004).

[40] V. R. Cooper, Van der Waals density functional: An appropriate exchange functional, Phys. Rev. B **81**, 161104(R) (2010).

[41] P. E. Blochl, Projector augmented-wave method, Phys. Rev. B **50**, 17953 (1994).